\documentclass[twocolumn]{aastex701}

\newcommand{\Gaia}{\textit{Gaia}}
\newcommand{\kpc}{\ensuremath{\rm kpc}}
\newcommand{\kms}{\ensuremath{\rm km\,s^{-1}}}
\newcommand{\Msun}{\ensuremath{\mathrm{M}_{\odot}}}
\newcommand{\masyr}{\ensuremath{\rm mas\,yr^{-1}}}
\newcommand{\secref}[1]{Section~\ref{#1}}
\newcommand{\figref}[1]{Figure~\ref{#1}}
\newcommand{\tabref}[1]{Table~\ref{#1}}
\newcommand{\appref}[1]{Appendix~\ref{#1}}

\shortauthors{Ferguson \& Shipp}
\submitjournal{ApJ}

\begin{document}

\title{\texttt{Wayfinding}: Stellar Streams Discovered with \Gaia\ DR4 and DELVE DR3}
\shorttitle{Stellar Streams with Gaia DR4 and DELVE DR3}

\correspondingauthor{Peter S. Ferguson}
\email[show]{pferguso@uw.edu}

\author[orcid=0000-0001-6957-1627,gname=Peter,sname=Ferguson]{Peter~S.~Ferguson}
\affiliation{Department of Astronomy and DiRAC Institute, University of Washington, Seattle, WA 98195, USA}
\email{pferguso@uw.edu}

\author[orcid=0000-0003-2497-091X,gname=Nora,sname=Shipp]{Nora~Shipp}
\affiliation{Department of Astronomy and DiRAC Institute, University of Washington, Seattle, WA 98195, USA}
\email{nshipp@uw.edu}

\begin{abstract}
We present 18\ new stellar stream candidates, 7\ of which we consider strong, and 3\ candidate extensions of known streams, found by combining deep DECam photometry from DELVE DR3 (the DECam Local Volume Exploration survey, Data Release 3) with proper motions from \Gaia\ Data Release 4 (DR4). The candidates are faint, with stellar masses of $\sim 10^2$--$10^4$\,\Msun\ in the detected segments and mean surface brightnesses of 33--37\ mag\,arcsec$^{-2}$, and the two narrowest have widths of 38--45\ pc, comparable to those of globular cluster streams. The DR4 proper motions are precise enough to select main-sequence stars in halo streams out to $\sim$20 \kpc\ and giants well beyond. We search the combined catalog over $\sim$16{,}000\ deg$^2$ of the southern sky with \texttt{Wayfinding}, a method that looks for groups of stars that share a proper motion and lie on an old, metal-poor isochrone, without using the positions of known streams. \texttt{Wayfinding} recovers 25\ of the 35\ known streams whose cataloged distances and proper motions lie within the ranges of the search. These discoveries show that deep photometry combined with \Gaia\ DR4 proper motions reaches a population of faint halo streams that is difficult to find with either alone, and these candidates are targets for spectroscopic follow-up. In the coming years, deep imaging from Rubin LSST, Euclid, and Roman, together with proper motions from LSST and Roman, will carry this approach to fainter and more distant streams throughout the Milky Way halo.
\end{abstract}


\section{Introduction} \label{sec:intro}

As the tidal remnants of disrupted globular clusters and dwarf galaxies, stellar streams preserve a record of how the Milky Way assembled (\citealt{Johnston:1998,Bullock:2005,Bell:2008}; for reviews, see \citealt{Newberg:2016,Bonaca:2025}) and provide some of the most sensitive tracers of its gravitational potential \citep[e.g.,][]{Johnston:1999,Koposov:2010,Law:2010,Bovy:2016,Ibata:2024}. Thin streams in particular respond to perturbations from dark matter subhalos and from the LMC \citep[e.g.,][]{Erkal:2016,Bonaca:2019,Erkal:2019,Vasiliev:2021,Shipp:2021}. Each of these applications benefits from a larger and more complete sample of streams that spans a wider range of distances, orbits, and progenitor masses.

Most known streams were first identified in one of two ways. Photometric searches select stars consistent with an old, metal-poor population in wide-field imaging and look for elongated overdensities on the sky \citep[e.g.,][]{Rockosi:2002,Grillmair:2006,Belokurov:2006,Koposov:2014,Bernard:2016,Shipp:2018}. Kinematic searches instead look for stars that share a proper motion along a common track, and with \Gaia\ astrometry \citep{Gaia:2016,Gaia:2018} they account for most of the streams discovered over the past decade \citep[e.g.,][]{Malhan:2018b,Ibata:2021,Ibata:2024}. Between them, these two approaches have identified more than one hundred stream candidates in the Milky Way halo \citep{Mateu:2023,Bonaca:2025}.

Photometric searches of deep imaging reach the main-sequence turnoffs of distant streams, but at low surface brightness they return many more candidate features than can be confirmed with photometry alone, because foreground structure and variations in survey depth can produce similar elongated overdensities. Kinematic searches separate streams from the foreground much more cleanly, but they are limited to stars with precise \Gaia\ proper motions. In DR3 \citep{Gaia:2023}, the proper motion uncertainties grow rapidly for stars fainter than $G \approx 19$ \citep{Lindegren:2021}, and the turnoffs of most streams beyond $\sim$15 \kpc\ are fainter than this. The longer observing baseline of \Gaia\ DR4 \citep{Gaia:2026} improves the proper motions most at these faint magnitudes. DELVE photometry \citep{Drlica-Wagner:2021} reaches well below the \Gaia\ limit over most of the high-latitude southern sky, so that DELVE colors and magnitudes, together with DR4 proper motions, can be used to select main-sequence stars in halo streams out to $\sim$20 \kpc\ and giants well beyond.

Using this combination of data, \citet{Shipp:2026} recently discovered Beas, a stream that extends over $\sim$55 deg within the DES footprint but was not identified by previous photometric searches or by searches of \Gaia\ DR3, so many more streams may become accessible when deep ground-based photometry over a large area of the sky is combined with \Gaia\ DR4 proper motions. In particular, a kinematic search at this depth may find streams that are too faint or too sparse to stand out in photometric maps, as well as extensions of streams that are already known.

Matched-filter searches of DES and DELVE photometry have revealed many streams in the southern sky \citep[e.g.,][]{Shipp:2018,Burdett:2026}, and STREAMFINDER has produced a large, homogeneous catalog of streams from \Gaia\ astrometry and photometry across the sky \citep{Malhan:2018b,Ibata:2021,Ibata:2024}. More recent searches of \Gaia\ data include StarStream, which has identified streams around many Galactic globular clusters in DR3 \citep{Chen:2025b,Chen:2026}, and the anomaly-detection search Via Machinae, applied to DR2 \citep{Hallin:2025}. Compared with searches that rely on \Gaia\ photometry alone, the DELVE photometry allows a cleaner isochrone selection at faint magnitudes, where the \Gaia\ colors become noisy.

\begin{figure*}
\centering
\includegraphics[width=\textwidth]{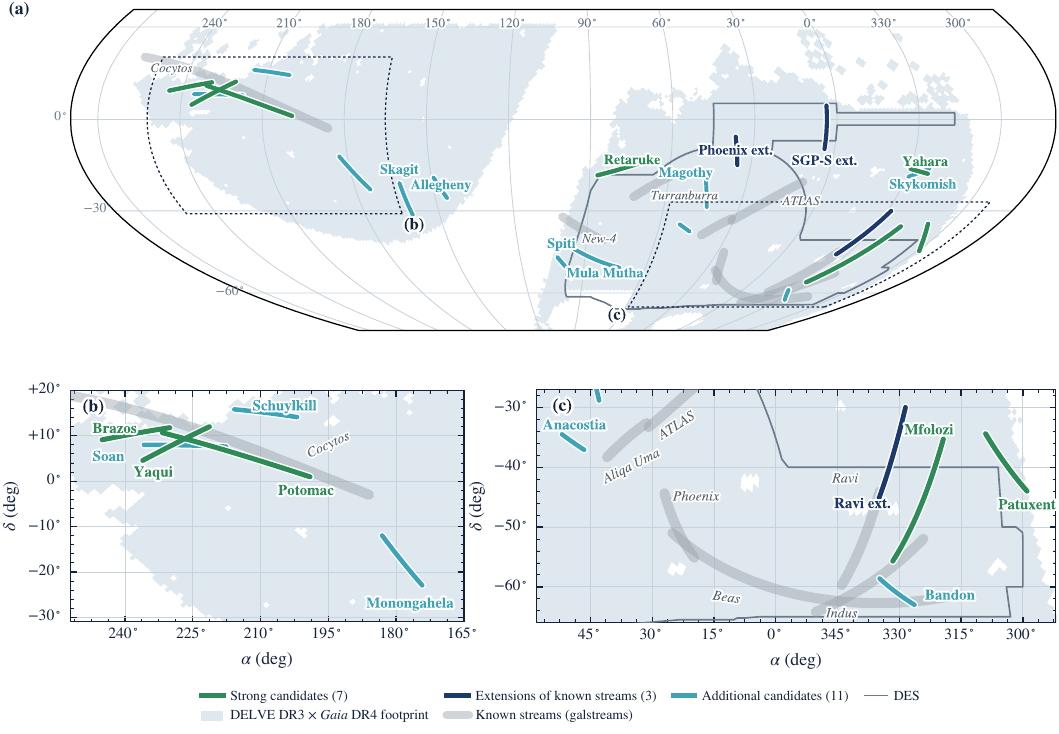}
\caption{Stream candidates on the sky. (a) The DELVE DR3 $\times$ \Gaia\ DR4 footprint searched (gray shading), the DES footprint (gray outline), and every candidate in \tabref{tab:stream_properties}, drawn as the great circle between its end points and colored by group: strong new candidates (green), extensions of known streams (dark blue), and additional candidates (teal). The candidates and extensions are labeled, the new candidates with their names (\appref{app:names}). Thick gray bands show the \texttt{galstreams} tracks \citep{Mateu:2023} of nearby known streams, with the track of Beas from \citet{Shipp:2026}. Dotted outlines mark the regions shown in the lower panels. (b) The northern part of the footprint along the track of Cocytos. (c) The southern edge of the DES footprint, around ATLAS-Aliqa Uma, Phoenix, Beas, Ravi, and Indus.}
\label{fig:footprint}
\end{figure*}

In this work, we present \texttt{Wayfinding}, a method to search for stellar streams in DELVE DR3 photometry combined with \Gaia\ DR4 proper motions without using the positions of known streams. The method looks for overdensities in proper motion among stars on an old, metal-poor isochrone and follows them across the sky. We compare the number of candidates with the number found in catalogs with shuffled proper motions, review the candidates individually, test the search on the known streams in the footprint, and measure the width, stellar mass, and surface brightness of each candidate. The search recovers 25\ of the 35\ known streams whose cataloged distances and proper motions lie within its ranges, and we find 18\ new stream candidates, 7\ of which we consider strong, together with 3\ candidate extensions of known streams (\figref{fig:footprint}).

We focus here on the detection of stream candidates, and we do not model their orbits or progenitors in detail. The search itself uses only DELVE DR3 photometry and \Gaia\ DR4 astrometry, and we use radial velocities (DESI DR1, \Gaia\ RVS, and SDSS DR18) only to check the properties of some candidates after they have been found. The case for each candidate therefore rests on its signal in proper motion and in the color--magnitude diagram, and we present the candidates, in particular the strong candidates, as targets for spectroscopic follow-up. We leave a quantitative characterization of the completeness of the search to future work.

We describe the data in \secref{sec:data}, the search in \secref{sec:blind}, and the measurement of stream properties in \secref{sec:properties}. We present the results in \secref{sec:results} and discuss them, together with our recovery of known streams, in \secref{sec:discussion}, and we summarize our conclusions in \secref{sec:conclusions} and list the names of the new candidates in \appref{app:names}.
\section{Data} \label{sec:data}

Our search uses a single catalog of DELVE DR3 photometry cross-matched with \Gaia\ DR4 astrometry, which we describe below together with the selection of stars used by the search.

\subsection{\Gaia\ DR4} \label{subsec:gaia}

The astrometric solution of \Gaia\ DR4 \citep{Gaia:2026} is built from 66 months of observations, almost twice as many as were used for DR3 \citep[34 months;][]{Gaia:2023}. For each source in the DR4 \texttt{gaia\_source} table we take the proper motions and parallaxes, their uncertainties and correlations, and the \texttt{ruwe} statistic, which we use as a measure of astrometric quality.
The proper motion uncertainties of DR4 are roughly three times smaller than those of DR3, as expected because the precision of the proper motions improves as the 1.5 power of the time span of the observations \citep{Gaia:2023}. The systematic errors in the DR4 astrometry are also better understood and mitigated, through improved models of the instrument and of the attitude of the satellite \citep{Hernandez:2026,Gaia:2026}.

\subsection{DELVE DR3} \label{subsec:delve}

The DECam Local Volume Exploration survey \citep[DELVE;][]{Drlica-Wagner:2021} builds contiguous coverage of the high-latitude southern sky from its own observations with the Dark Energy Camera \citep[DECam;][]{Flaugher:2015} and from archival DECam programs. We use photometry from the DELVE DR3 Gold catalog \citep[see][]{Tan:2026a,Drlica-Wagner:inprep}, a subset of which is the DES Y6 Gold catalog \citep{Bechtol:2025}. We take the $g$- and $r$-band \texttt{PSF\_MAG\_APER\_8} magnitudes and correct them for extinction with the \citet{Schlegel:1998} reddening map, and all $g$ and $r$ magnitudes quoted below are dereddened.
To select stars, we keep the sources that the DR3 XGBoost morphological classifier identifies as point sources (\texttt{EXT\_XGB} $= 0$ or 1, i.e.\ high-confidence and likely stars; \citealt{Tan:2026a}). We also require \texttt{FLAGS\_FOREGROUND} $= 0$, which removes the regions around bright stars and large nearby galaxies, and \texttt{FLAGS\_GOLD} $= 0$, which removes sources with unreliable photometry. The resulting star catalog contains 251\ million sources over $\approx$16{,}000\ deg$^2$ and reaches a median $10\sigma$ depth of $g \sim 24.1$.

\subsection{Cross-match} \label{subsec:xmatch}

We match DELVE DR3 stars to \Gaia\ DR4 sources within a radius of $1\arcsec$ and store the matched catalog in the HATS format \citep{Caplar:2025}.
Of the 251\ million DELVE stars, 76\ million (30\%) have a \Gaia\ DR4 counterpart. We keep the DELVE stars without a \Gaia\ counterpart in the catalog, but use them only in the Hess diagrams and matched-filter maps ($16 < g < 23.5$) with which we review the candidates (\secref{subsec:blind_review}); every selection used in the search requires a proper motion. \figref{fig:footprint}a shows the footprint and the candidates presented in this work.

\subsection{Star selection} \label{subsec:blind_sample}
For the search, we select stars with measured proper motions at $|b| > 12^\circ$, with $16.5 < g < 21.7$ and $-0.6 < g - r < 1.3$, \texttt{ruwe} $< 1.4$ to remove sources with poor astrometric solutions, and proper motion uncertainties below 0.6 \masyr\ in both components, $\mu_{\alpha}$ and $\mu_\delta$, where throughout this paper $\mu_{\alpha}$ includes the $\cos\delta$ factor. We remove nearby foreground stars by requiring $\varpi - 2\sigma_\varpi < 0.1$ mas. The resulting selection contains $25\times 10^6$ stars. We carry out the search in HEALPix pixels at $N_{\rm side} = 16$, which are 3.7 deg across and which we refer to as tiles.
\section{The \texttt{Wayfinding} Search} \label{sec:blind}

\begin{figure*}[ht!]
\centering
\includegraphics[width=\textwidth]{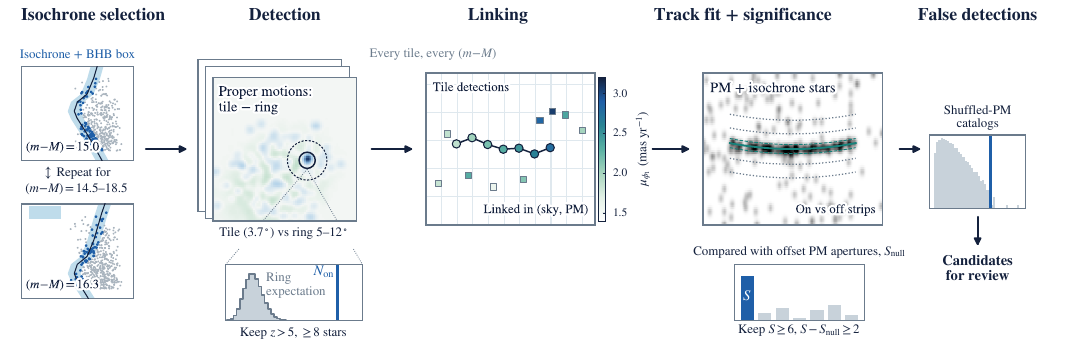}
\caption{Schematic of \texttt{Wayfinding}, illustrated with a synthetic field and a mock stream. From left to right: at each distance modulus, we select stars within 0.08 mag of the isochrone or in the blue horizontal branch selection box; in each 3.7 deg tile, we compare the proper motion distribution with that in a ring of tiles 5--12 deg away and keep peaks with $z>5$ and at least 8 excess stars; we join the detections in neighboring tiles with a friends-of-friends algorithm in position and proper motion and merge groups that lie along a common great circle; we fit a track to each candidate and measure its significance $S$ in a narrow on-stream region along the track relative to off-stream regions farther away, together with $S_{\rm null}$, the same quantity with the proper motion selection shifted; and we compare the number of candidates with that from catalogs with shuffled proper motions. We then identify the candidates associated with known structures and review the remaining candidates individually (\secref{subsec:blind_review}).
\label{fig:schematic}}
\end{figure*}

\texttt{Wayfinding} is an automated, blind search for stellar streams, shown schematically in \figref{fig:schematic}. In each tile of the sky (3.7 deg across) and at each distance in a grid, it selects the stars that are consistent with an old, metal-poor stellar population at that distance and compares their proper motion distribution with that of the same selection in a ring of surrounding tiles, to find overdensities in proper motion. Overdensities in neighboring tiles with consistent proper motions are then linked and merged along great circles to form stream candidates, and for each candidate we fit a track in a great-circle frame $(\phi_1, \phi_2)$ and measure its significance by comparing the stars along the track with those in off-stream regions farther away (\secref{subsec:blind_pm}). We compare the number of candidates with the number found by repeating the search on catalogs with shuffled proper motions, identify the candidates associated with known structures (\secref{subsec:blind_union}), and inspect the remaining candidates visually (\secref{subsec:blind_review}).

\subsection{Detection of candidates} \label{subsec:blind_pm}

\subsubsection{Detection in individual tiles} \label{subsec:blind_detect}

Throughout this section, a detection is an overdensity in proper motion in one tile at one distance modulus, a group is a set of detections joined across neighboring tiles (\secref{subsec:blind_link}), and a candidate is a group, or a set of merged groups, that remains after the steps described below. We carry out the detection separately in each tile and at each distance modulus from $(m-M) = 14.5$ to 18.5 in steps of 0.5. At each distance modulus, we keep stars that lie within 0.08 mag of an old, metal-poor PARSEC isochrone (13.5 Gyr, $Z = 0.0003$, or $\mathrm{[Fe/H]} = -1.7$; \citealt{Bressan:2012}) or are consistent with being blue horizontal branch stars within 0.3 mag of that distance modulus \citep{Deason:2011}, and that have proper motion uncertainties below 0.35 \masyr, equal to the radius of the proper motion aperture used below.

In each tile, we count the stars within a 0.35 \masyr\ aperture centered on each point of a grid with a spacing of 0.1 \masyr\ over $|\mu_{\alpha}| < 8$ and $|\mu_\delta| < 8$ \masyr, and compare this count with the count in the same aperture in a ring of tiles 5--12 deg away, scaled to match the tile in an annulus 0.8--1.6 \masyr\ around the aperture. We express the excess as a significance $z$, the excess divided by its expected uncertainty, which includes the Poisson noise of the scaled ring count, the uncertainty of the scaling, and a 5\% systematic term. We keep peaks with $z > 5$ and at least 8 excess stars, which gives 11{,}112\ detections over the full footprint. Many of these detections are noise, which the steps below reject, and we estimate how many candidates noise alone produces by repeating the full search on catalogs with shuffled proper motions (\secref{subsec:blind_union}).

\subsubsection{Joining detections across tiles} \label{subsec:blind_link}

We then join detections in neighboring tiles with a friends-of-friends algorithm in sky position and proper motion, with linking lengths of 5.5 deg on the sky and $0.25 + 0.04\,\Delta\theta$ \masyr\ in proper motion, where $\Delta\theta$ is the separation of the tiles in degrees. In a second step, we merge groups that lie along a common great circle and follow a linear gradient in proper motion. The full set of parameters of the search will be described in a future publication.

Where the density of stars in proper motion is high, as near the Magellanic Clouds, the friends-of-friends algorithm can chain together detections from unrelated structures into groups that are too large to be fitted as single streams. We therefore split each group of more than 30\ tiles by linking its detections again with the linking length in proper motion reduced by a factor of 0.6, up to three times. In total, the 11{,}112\ detections form 3122\ groups after splitting and 1978\ candidates after the merge along great circles.

\subsubsection{Track fits and significance} \label{subsec:blind_track}

We fit tracks to the candidates that span at least two tiles or have $z_{\rm tot} \geq 5$, where the total significance $z_{\rm tot}$ is the quadrature sum of the significances of their detections, so that strong candidates detected in a single tile are also fitted. We chose this threshold, and the splitting of large groups (\secref{subsec:blind_link}), after tests with injected streams. In a great-circle frame $(\phi_1, \phi_2)$ through the tiles of each candidate, we select stars on the isochrone and along a polynomial model of the proper motion as a function of $\phi_1$, and fit a polynomial track $\phi_2(\phi_1)$ by maximizing the kernel-weighted number of stars along it. For each candidate we also record the width, length, and distance modulus measured along the track, the excess of stars at other proper motions in the same on-stream region, the asymmetry in survey coverage between the two sides of the track ($|N_{\rm L} - N_{\rm R}|/(N_{\rm L} + N_{\rm R})$, where $N_{\rm L}$ and $N_{\rm R}$ count all stars in the two off-stream regions), and the angle between the reflex-corrected proper motion and the track.

We define the significance $S$ of a candidate as the significance of the excess of stars in an on-stream region of half-width $w$ around the track relative to off-stream regions that extend from $\max(2, 2w + 0.5)$ to 5 deg away, where $w$ is the value among 0.25, 0.5, 0.75, and 1 deg that maximizes $S$. We compute $S$ as for $z$, with the off-track counts scaled by the ratio of all stars in the on- and off-stream regions, and when the on-stream region holds fewer than 60 stars, we use the smaller of this value and the significance of the Poisson tail probability. As a control, we compute the same quantity with the proper motion aperture shifted by 1.1 \masyr\ (about three aperture radii) in six directions 60 deg apart, and denote the maximum of these six offset-aperture controls $S_{\rm null}$. We keep candidates with $S \geq 6$ and $S - S_{\rm null} \geq 2$, so that each candidate is significant on its own and more significant than the same region at shifted proper motions. We also require at least 10 excess stars along the track, so that each candidate can be characterized; an excess at other proper motions in the same region below $5\sigma$, to reject regions that are overdense at all proper motions; and a coverage asymmetry below 0.8, to reject features at the edges of the survey. Over the full footprint, 568\ candidates have $S \geq 6$, and 244\ pass all of these cuts, including those associated with known structures.

\subsection{Significance and known structures} \label{subsec:blind_union}

We estimate the number of false detections by running the full search on catalogs in which the proper motions (with their uncertainties) of all stars of the selection of \secref{subsec:blind_sample} are shuffled within HEALPix pixels at $N_{\rm side} = 2$ or 8 (29 or 7 deg across) and within 0.5 mag bins in $g$. The larger pixels average out gradients in the proper motion distribution and so give an optimistic estimate of the number of false detections, while the smaller ones keep these gradients but let part of a stream that spans several tiles survive the shuffling, and so give a conservative one. The shuffling removes spatially coherent structure in proper motion on scales smaller than the pixels while preserving the distribution of stars on the sky, in color and magnitude, and in proper motion within each pixel, so the shuffled catalogs retain large real structures, such as the periphery of the Magellanic Clouds and the Sagittarius stream, but do not reproduce small-scale artifacts of the survey. On average, 72\ candidates per footprint from the shuffled catalogs pass our cuts, compared with 129\ candidates with no known counterpart in the real catalog (7.1\ and 37\ at $S \geq 10$). We chose the cuts on $S$ and $S - S_{\rm null}$ to reduce the candidates to a number that we can review individually. Because $S$ does not use the color--magnitude diagram or the matched-filter map of a candidate, which carry much of the information in the review (\secref{subsec:blind_review}), we do not use it to assess whether an individual candidate is real.

We label a candidate as a known structure in three cases. First, at least 30\% of the points along its track lie within 1.5 deg (8 deg for the Sagittarius stream) of a \texttt{galstreams} track \citep{Mateu:2023} with a median proper motion that agrees within 1 \masyr\ and, where the catalog gives a distance, a median distance modulus that agrees within 1 mag. Second, it lies within 2 deg (or three half-light radii) of a globular cluster or dwarf galaxy in the Local Volume Database \citep{Pace:2025} with a proper motion that agrees within 0.6 \masyr. Third, it follows five or more STREAMFINDER members within 1.5 deg of its track and 0.8 \masyr\ of its proper motion \citep{Ibata:2024}.

We also set aside candidates near the Magellanic Clouds or the core of the Sagittarius dwarf galaxy, and candidates at $(m-M) \geq 17$ with a proper motion within 0.4 \masyr\ of zero. The second criterion guards against quasars and compact galaxies, which pass our selections and form an overdensity at zero proper motion in every field. It may also remove some distant streams, because their reflex motion beyond $\sim$30 \kpc\ is only $\lesssim$2 \masyr. Of the 244\ candidates that pass our cuts, 83\ match \texttt{galstreams} tracks or STREAMFINDER members, 32\ match other known objects, lie in the regions of Sagittarius or the Magellanic Clouds, or lie near zero proper motion, and 129\ have no known counterpart.

\subsection{Review of the remaining candidates} \label{subsec:blind_review}

The candidates that we present are those found by the search that have no known counterpart and survive a visual review. For each candidate that enters the review, we construct a three-panel figure (\figref{fig:rows_strong_1}) that shows a matched-filter map of the stars that pass the proper motion and color--magnitude selections, the difference in proper motion between the stars on and off the track that pass the spatial and color--magnitude selections, and the color--magnitude diagram of the stars that pass the spatial and proper motion selections. We refit the isochrone to the background-subtracted Hess diagram of the deep DELVE photometry along the track, with the distance modulus, metallicity, and age free. The metallicities and ages in \tabref{tab:stream_properties} come from a second fit with the distance modulus held fixed.

As a further check in the review, we compare each candidate with matched-filter maps of the DELVE photometry alone, which reaches $g = 23.5$, $\sim$2 mag fainter than \Gaia. We select DELVE stars with $16 < g < 23.5$ near the isochrone or in the blue horizontal branch selection at distance moduli from 15.0 to 20.5, count them in $N_{\rm side} = 512$ HEALPix pixels in six bins of $g$ weighted by the matched filter, and subtract a background smoothed on 1.5 deg scales.

In the review we count only positive evidence: the absence of a signal in the deep Hess diagram or matched-filter map does not count against a candidate, because many real streams are too distant or too faint for DELVE DR3 (\secref{subsec:disc_routes}). We reject a candidate when a region displaced by 8 deg in $\phi_2$, at the same proper motion, gives a better isochrone fit than the candidate itself, when its tangential velocity is implausibly large for a halo star ($\gtrsim$500 \kms, judged case by case), when it is a recovery of a known structure as labeled by the criteria of \secref{subsec:blind_union} or is associated with the disk, or when it has too few member stars.

We divide the candidates that remain into our strong candidates and additional candidates on the basis of the measured properties of each candidate together with our visual assessment of the candidate figures (Figures~\ref{fig:rows_strong_1}--\ref{fig:rows_weaker_2}), and not on a threshold in any one quantity. Candidates that are plausibly associated with a known stream but are not labeled as known structures are listed with the extensions of known streams (\secref{sec:res_ext}).
\section{Stream Properties} \label{sec:properties}

For each candidate in \tabref{tab:stream_properties}, we measure its width, track, proper motion, and number of members (\secref{subsec:prop_width}), its stellar mass, luminosity, and surface brightness (\secref{subsec:prop_mass}), and limits on its velocity dispersion together with a progenitor mass estimated from its width (\secref{subsec:prop_disp}). We use the stars selected as in the candidate figures (Figures~\ref{fig:rows_strong_1}--\ref{fig:rows_weaker_2}), which lie within 0.08 mag of the refitted isochrone or in the blue horizontal branch box and have proper motions within $\approx$0.35 \masyr\ of that of the candidate. We describe the candidates individually in \secref{sec:results}.

\tabletypesize{\scriptsize}
\begin{deluxetable*}{lccccccccccc}
\tablecaption{Properties of the stream candidates, grouped into our strong candidates, extensions of known streams, and additional candidates \label{tab:stream_properties}}
\tablewidth{0pt}
\tablehead{
\colhead{Name} & \colhead{$\alpha_1$} & \colhead{$\delta_1$} & \colhead{$\alpha_2$} & \colhead{$\delta_2$} & \colhead{$(m-M)$} & \colhead{$L$} & \colhead{$w$} & \colhead{$\mu_{\alpha}$} & \colhead{$\mu_{\delta}$} & \colhead{[Fe/H]} & \colhead{$N_{\rm mem}$} \\
\colhead{} & \colhead{(deg)} & \colhead{(deg)} & \colhead{(deg)} & \colhead{(deg)} & \colhead{mag (kpc)} & \colhead{deg (kpc)} & \colhead{deg (pc)} & \colhead{(\masyr)} & \colhead{(\masyr)} & \colhead{} & \colhead{}
}
\startdata
\cutinhead{Strong candidates}
Patuxent & 299.0 & $-$44.0 & 309.1 & $-$34.4 & 14.92 (9.6) & 12.7 (2.1) & 0.23 (38) & 2.20 & $-$2.85 & $-$1.82 & 108 \\
Yaqui & 221.3 & 12.0 & 236.1 & 4.6 & 15.78 (14.3) & 16.4 (4.1) & 1.18 (296) & $-$6.34 & $-$0.38 & $-$2.07 & 234 \\
Potomac & 199.0 & 0.9 & 231.7 & 10.7 & 16.47 (19.7) & 33.9 (11.6) & 1.44 (494) & 1.88 & $-$0.66 & $-$1.32 & 200 \\
Brazos & 230.1 & 11.8 & 245.1 & 9.1 & 16.00 (15.8) & 15.0 (4.1) & 1.27 (352) & 1.81 & $-$2.75 & $-$2.27 & 108 \\
Mfolozi & 319.3 & $-$35.3 & 331.6 & $-$55.7 & 16.00 (15.8) & 22.0 (6.1) & 1.01 (279) & 1.80 & $-$6.05 & $-$1.97 & 331 \\
Yahara & 322.6 & $-$17.7 & 329.8 & $-$16.1 & 15.35 (11.7) & 7.1 (1.5) & 0.36 (75) & $-$2.35 & $-$5.45 & $-$1.12 & 40 \\
Retaruke & 69.0 & $-$13.5 & 87.1 & $-$18.2 & 17.49 (31.5) & 18.0 (9.9) & 1.84 (1013) & 0.29 & $-$1.03 & $-$1.62 & 288 \\
\cutinhead{Extensions of known streams}
Phoenix ext.\@ & 36.8 & $-$5.7 & 35.0 & $-$14.9 & 15.52 (12.7) & 9.3 (2.1) & 0.48 (108) & 2.98 & $-$0.51 & $-$2.52 & 73 \\
Ravi ext.\@ & 328.5 & $-$30.0 & 334.9 & $-$45.2 & 16.62 (21.1) & 16.0 (5.9) & 0.94 (346) & 1.20 & $-$3.77 & $-$1.47 & 371 \\
SGP-S ext.\@ & 3.7 & 4.3 & 3.7 & $-$9.7 & 15.26 (11.3) & 14.0 (2.8) & 1.19 (234) & 1.13 & 1.28 & $-$1.97 & 61 \\
\cutinhead{Additional candidates}
Allegheny & 145.4 & $-$25.8 & 149.2 & $-$18.9 & 15.67 (13.6) & 7.8 (1.8) & 0.42 (101) & 0.99 & 0.89 & $-$2.07 & 39 \\
Bandon & 326.3 & $-$63.0 & 334.8 & $-$58.6 & 15.84 (14.7) & 6.0 (1.5) & 0.54 (140) & 2.95 & $-$0.75 & $-$1.57 & 34 \\
Magothy & 42.9 & $-$28.9 & 46.1 & $-$18.8 & 16.12 (16.7) & 10.5 (3.1) & 1.08 (316) & 2.85 & $-$0.25 & $-$1.77 & 71 \\
Spiti & 98.8 & $-$49.8 & 102.8 & $-$46.1 & 14.86 (9.4) & 4.5 (0.7) & 0.49 (80) & $-$0.85 & $-$3.15 & $-$1.42 & 20 \\
Soan & 217.6 & 7.6 & 235.8 & 8.0 & 16.20 (17.4) & 18.0 (5.5) & 1.51 (459) & 1.60 & $-$1.64 & $-$1.47 & 90 \\
Skagit & 160.9 & $-$31.6 & 162.5 & $-$20.7 & 15.59 (13.1) & 11.0 (2.5) & 0.70 (160) & $-$0.57 & $-$3.83 & $-$1.12 & 57 \\
Schuylkill & 215.8 & 15.8 & 201.9 & 14.1 & 16.66 (21.5) & 13.6 (5.1) & 1.57 (588) & $-$0.46 & $-$1.39 & $-$1.37 & 229 \\
Skykomish & 322.7 & $-$16.0 & 329.5 & $-$18.7 & 15.11 (10.5) & 7.0 (1.3) & 0.89 (163) & $-$6.55 & $-$3.45 & $-$1.77 & 17 \\
Mula Mutha & 72.5 & $-$50.1 & 95.2 & $-$43.2 & 14.79 (9.1) & 17.0 (2.7) & 0.97 (154) & 0.49 & $-$3.60 & $-$1.72 & 63 \\
Anacostia & 46.5 & $-$37.1 & 51.9 & $-$34.5 & 15.74 (14.1) & 5.0 (1.2) & 0.18 (45) & 5.05 & $-$0.45 & $-$1.72 & 41 \\
Monongahela & 174.2 & $-$23.0 & 183.1 & $-$12.0 & 15.54 (12.8) & 13.9 (3.1) & 1.80 (404) & $-$0.43 & 1.04 & $-$1.72 & 87 \\
\enddata
\tablecomments{Ends, length, $(m-M)$, proper motion, and [Fe/H] are from the review of each candidate (\secref{subsec:blind_review}), with $(m-M)$ and [Fe/H] from the refitted isochrone. Distance (kpc), physical length (kpc), and physical width (pc) follow in parentheses, at the refit $(m-M)$. $N_{\rm mem}$ is the number of selected members (\secref{sec:properties}). Width is the Gaussian $\sigma$ of the $\phi_2$ profile of the selected stars (\secref{subsec:prop_width}); Associations with known streams follow \texttt{galstreams} \citep{Mateu:2023} and STREAMFINDER where available. Grouping: the first set lists our strong new candidates, the second set extensions of known streams, and the third set additional candidates that we consider less secure. The split between the strong and additional candidates combines the measured properties of each candidate with our visual assessment of the candidate figures rather than a threshold in any one quantity, so it is partly subjective (\secref{sec:results}).}
\end{deluxetable*}
\tabletypesize{\scriptsize}
\begin{deluxetable}{lccccc}
\tablecaption{Structural and population properties of the stream candidates, measured from the selected stars (\secref{sec:properties}) \label{tab:stream_derived}}
\tablewidth{0pt}
\tablehead{
\colhead{Name} & \colhead{$\log_{10} M_\star$} & \colhead{$M_V$} & \colhead{$\langle\mu_V\rangle$} & \colhead{$\sigma_v$} & \colhead{$\sigma_{v,{\rm pred}}$} \\
\colhead{} & \colhead{($\Msun$)} & \colhead{(mag)} & \colhead{(mag arcsec$^{-2}$)} & \colhead{(\kms)} & \colhead{(\kms)}
}
\startdata
\cutinhead{Strong candidates}
Patuxent & $2.76 \pm 0.05$ & $-$1.5 & 33.5 & \nodata & 1.6 \\
Yaqui & $3.38 \pm 0.04$ & $-$3.1 & 34.9 & \nodata & 5.9 \\
Potomac & $3.55 \pm 0.06$ & $-$3.5 & 36.2 & \nodata & 6.2 \\
Brazos & $3.10 \pm 0.04$ & $-$2.4 & 35.7 & $9.9^{+1.2}_{-1.4}$ & 6.5 \\
Mfolozi & $3.60 \pm 0.04$ & $-$3.6 & 34.7 & \nodata & 5.2 \\
Yahara & $2.44 \pm 0.15$ & $-$0.7 & 34.6 & \nodata & 1.7 \\
Retaruke & $4.21 \pm 0.08$ & $-$5.1 & 35.1 & \nodata & 5.4 \\
\cutinhead{Extensions of known streams}
Phoenix ext.\@ & $2.80 \pm 0.04$ & $-$1.6 & 34.5 & $<5.0$ & 1.3 \\
Ravi ext.\@ & $3.92 \pm 0.05$ & $-$4.3 & 34.2 & \nodata & 4.2 \\
SGP-S ext.\@ & $2.64 \pm 0.05$ & $-$1.2 & 36.1 & \nodata & 3.5 \\
\cutinhead{Additional candidates}
Allegheny & $2.54 \pm 0.06$ & $-$1.0 & 35.0 & $<8.2$ & 1.3 \\
Bandon & $2.45 \pm 0.06$ & $-$0.8 & 35.2 & $<8.2$ & 2.7 \\
Magothy & $2.98 \pm 0.07$ & $-$2.0 & 35.7 & \nodata & 3.1 \\
Spiti & $1.96 \pm 0.07$ & 0.4 & 35.1 & $<3.7$ & 1.3 \\
Soan & $3.14 \pm 0.06$ & $-$2.4 & 36.3 & \nodata & 7.1 \\
Skagit & $2.63 \pm 0.14$ & $-$1.2 & 35.6 & \nodata & 2.3 \\
Schuylkill & $3.68 \pm 0.06$ & $-$3.8 & 35.1 & \nodata & 6.1 \\
Skykomish & $2.07 \pm 0.09$ & 0.3 & 36.3 & $<4.4$ & 4.2 \\
Mula Mutha & $2.46 \pm 0.08$ & $-$0.8 & 36.0 & \nodata & 2.5 \\
Anacostia & $2.56 \pm 0.06$ & $-$1.0 & 33.6 & $<5.3$ & 0.5 \\
Monongahela & $2.86 \pm 0.10$ & $-$1.7 & 36.2 & \nodata & 6.4 \\
\enddata
\tablecomments{Distances, physical lengths, and widths are in \tabref{tab:stream_properties}. $M_\star$: stellar mass for a \citet{Kroupa:2001} IMF, corrected for the \Gaia\ match completeness and the proper motion aperture; the \citet{Chabrier:2003} IMF gives masses 2--8\% lower. $\langle\mu_V\rangle$: mean surface brightness within $\pm1\sigma_{\phi_2}$ over the length. $\sigma_v$: intrinsic velocity dispersion from the proper motions, where the fit converges to a cold component, with $1\sigma$ uncertainties where it is resolved and as a 95\% upper limit otherwise. $\sigma_{v,{\rm pred}} = v_c\,w/R$: dispersion expected from the width.}
\end{deluxetable}

\subsection{Width, track, and proper motion} \label{subsec:prop_width}

We fit the distribution in $\phi_2$ of the selected stars along the track with a Gaussian of width $w$ (allowed between 0.05 and 5 deg) and center $\phi_{2,0}$ on a linear background, by maximizing the unbinned likelihood, and compute the test statistic TS relative to the background alone. The number of members, $N_{\rm mem}$, is the integral of the Gaussian, and we estimate uncertainties by bootstrap resampling. For candidates wider than 1 deg, $N_{\rm mem}$ exceeds the excess seen in the candidate figures by a factor of $\approx$2.3, and we therefore regard their stellar masses as upper limits. We measure the proper motion of each candidate as the mean proper motion of the selected stars within $2w$ of the track, after subtracting the stars in off-stream regions on either side of the track, well outside the stream and scaled by their area.

\tabref{tab:stream_properties} lists the widths and \tabref{tab:stream_derived} the derived quantities. The widths range from 0.18 to 1.84 deg, or from 38 to 1013 pc at the distances of the candidates. Only Anacostia has $w < 0.2$ deg (45 pc), and Patuxent (0.23 deg) is the narrowest in physical width (38 pc); both are comparable to the widths of globular cluster streams. At the other extreme, 10 of the 21 candidates have $w > 1$ deg. The candidates contain 17 to 371 members. We compare the sizes and distances of the candidates with those of the cataloged streams in \secref{subsec:disc_routes}.

\subsection{Stellar mass, luminosity, and surface brightness} \label{subsec:prop_mass}

We convert $N_{\rm mem}$ into a stellar mass by simulating the stellar population of each candidate: we sample stars from its isochrone with a \citet{Kroupa:2001} initial mass function, apply the same selection as to the data, including the photometric uncertainties of DELVE, the fraction of DELVE stars with a \Gaia\ DR4 counterpart, and the proper motion aperture, and scale the simulated population to the observed number of members. The same population gives the absolute magnitude $M_V$ \citep{Jordi:2006} and the mean surface brightness $\langle\mu_V\rangle$ within $\pm w$ of the track. The detected segments of the candidates have stellar masses of $\approx 90$ to $1.6\times10^4\,\Msun$, absolute magnitudes $-5.1 \leq M_V \leq 0.4$, and mean surface brightnesses of 33.5 to 36.3 mag\,arcsec$^{-2}$ (\tabref{tab:stream_derived}). These are rough estimates: they count only living stars, omit the light of the horizontal branch, and for the widest candidates rest on an $N_{\rm mem}$ that may be overestimated (\secref{subsec:prop_width}).

\subsection{Velocity dispersion and progenitor mass} \label{subsec:prop_disp}

We estimate the mass of the progenitor of each candidate from its physical width following the method of \citet{Erkal:2016}, with the enclosed mass and circular velocity of the \texttt{MilkyWayPotential2022} model of \texttt{gala} \citep{Price-Whelan:2017}. The progenitor masses inferred in this way range from $9\times10^3\,\Msun$ for Anacostia to $2.0\times10^6$--$2.0\times10^7$\,\Msun\ for those with $w > 1$ deg. A dynamical mass much larger than the stellar mass can be a sign of a dwarf galaxy progenitor, although spectroscopy is needed to confirm this. The measured widths can also be broadened by the depth of the stream along the line of sight, by curvature that the fitted track does not follow, by residual field stars within the selection, by unrelated structure, or by perturbations, including those from the time evolution of the host potential \citep{Arora:2026}, so these progenitor masses are only approximate.

To measure the velocity dispersion, we fit the proper motions of the selected stars within $2w$ of the track with a Gaussian stream component, whose variance is the sum of an intrinsic dispersion and the uncertainty of each star, and a background component fixed from the stars off the track. We treat a dispersion as resolved only if it exceeds 0.02 \masyr, which we adopt as a floor for the systematic uncertainties of the \Gaia\ DR4 proper motions. At the distances of our candidates, the proper motion uncertainties of individual stars ($\sim$0.1--0.5 \masyr) correspond to tens of \kms, so the proper motions constrain the intrinsic velocity dispersion in the plane of the sky only for a minority of the candidates, and mostly as upper limits. The fit converges for seven candidates. It resolves a dispersion only for Brazos (\tabref{tab:stream_derived}) and gives 95\% upper limits for the other six ($\sigma_v < 3.7$ \kms\ for Spiti, $<4.4$ \kms\ for Skykomish, $<5.0$ \kms\ for the Phoenix extension, $<5.3$ \kms\ for Anacostia, $<8.2$ \kms\ for Bandon, and $<8.2$ \kms\ for Allegheny), none of which is in tension with the dispersion predicted from the width (\figref{fig:width_disp}). For the other candidates, the stars in the aperture are dominated by the field, and the fit gives no useful constraint. Radial velocities are needed to measure the dispersions of the narrow candidates.
\section{Results} \label{sec:results}

\begin{figure*}[tp]
\centering
\includegraphics[width=0.93\textwidth]{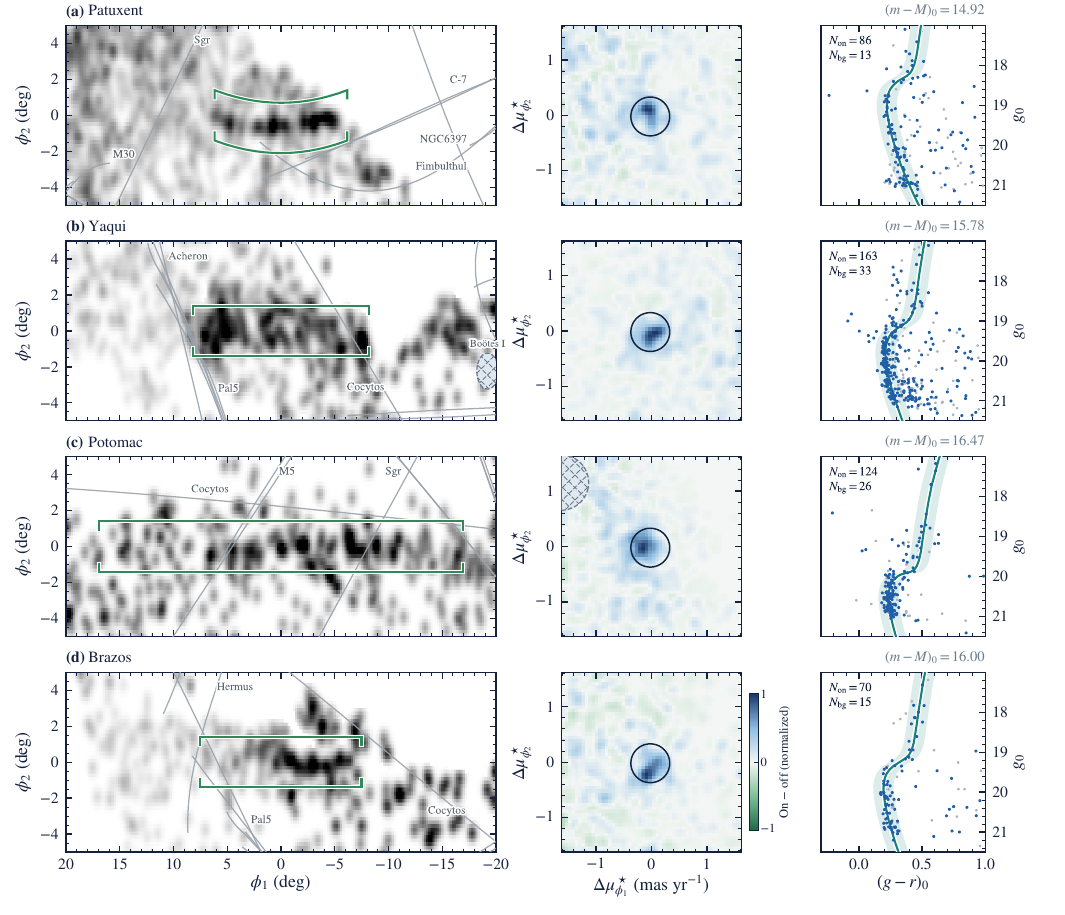}
\caption{Strong new candidates: (a) Patuxent, (b) Yaqui, (c) Potomac, (d) Brazos. Each row shows one candidate, labeled with its name (or, for extensions, the known stream) and the distance modulus of the selection. Left: density of the stars selected on the isochrone and at the proper motion of the candidate, normalized in each column of $\phi_1$, in the great-circle frame of the candidate ($\phi_1 = 0$ at the midpoint of the track); colored brackets mark the extent of the candidate, and known streams are shown in gray. Middle: proper motion density of the isochrone-selected stars on the track minus the scaled off-track density, as offsets from the reflex-corrected proper motion of the candidate and normalized to $\pm1$; the circle marks the proper motion selection. Right: color--magnitude diagram of the stars in the proper motion selection on (colored) and off (gray, scaled) the track, with the isochrone and the $\pm0.08$ mag selection; $N_{\rm on}$ is the number of selected stars on the track and $N_{\rm bg}$ the number expected from the off-track field. Cross-hatched regions mask the quasars and galaxies at zero observed proper motion (\secref{subsec:blind_union}), stars at the proper motion of the Magellanic Clouds, and the Bo\"otes I and Crater II dwarf galaxies.
\label{fig:rows_strong_1}}
\end{figure*}

\begin{figure*}[tp]
\centering
\includegraphics[width=0.93\textwidth]{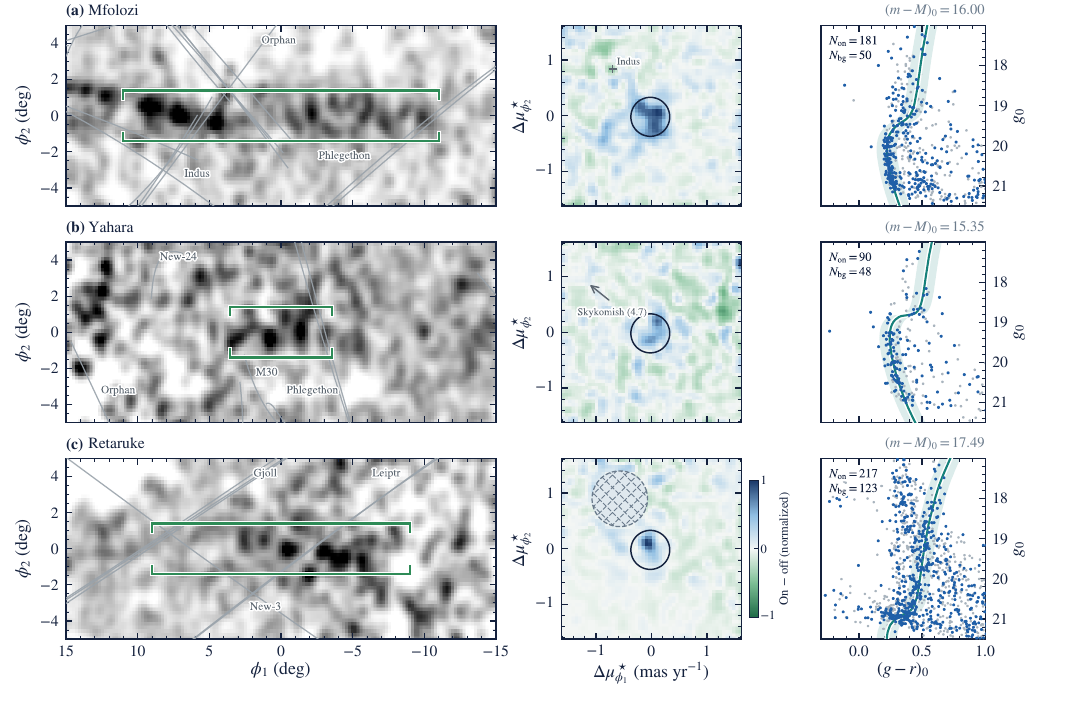}
\caption{Strong new candidates (continued): (a) Mfolozi, (b) Yahara, (c) Retaruke. Panels as in \figref{fig:rows_strong_1}.
\label{fig:rows_strong_2}}
\end{figure*}

\begin{figure*}[tp]
\centering
\includegraphics[width=0.93\textwidth]{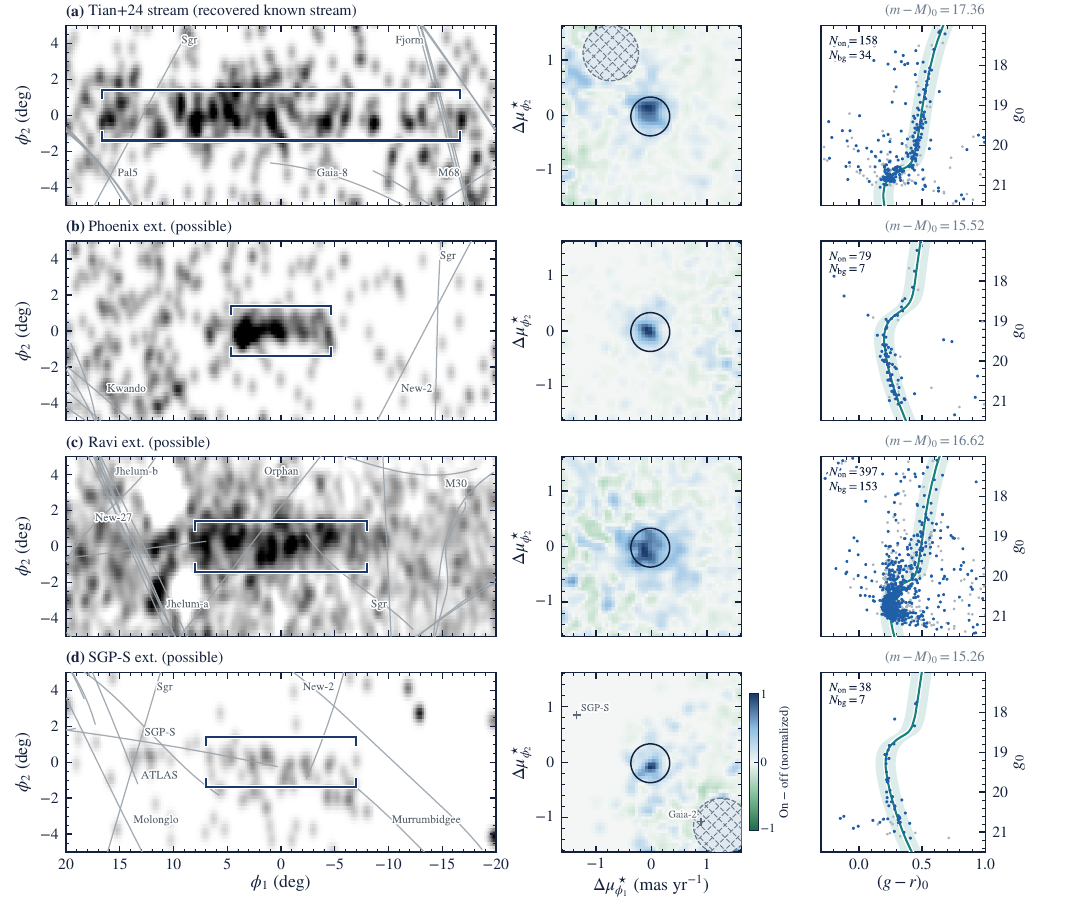}
\caption{A recovered known stream and extensions of known streams: (a) Tian+24 stream, the retrograde stream of \citet{Tian:2024}, which we recover over 33 deg down to its main-sequence turnoff and do not count as an extension; (b) Phoenix ext.\@, along the extrapolated track of Phoenix; (c) Ravi ext.\@, collinear with Ravi; (d) SGP-S ext.\@, possibly a northern continuation of SGP-S \citep{Yang:2022b,Ibata:2024}. Panels as in \figref{fig:rows_strong_1}.
\label{fig:rows_extensions_1}}
\end{figure*}

\begin{figure*}[tp]
\centering
\includegraphics[width=0.93\textwidth]{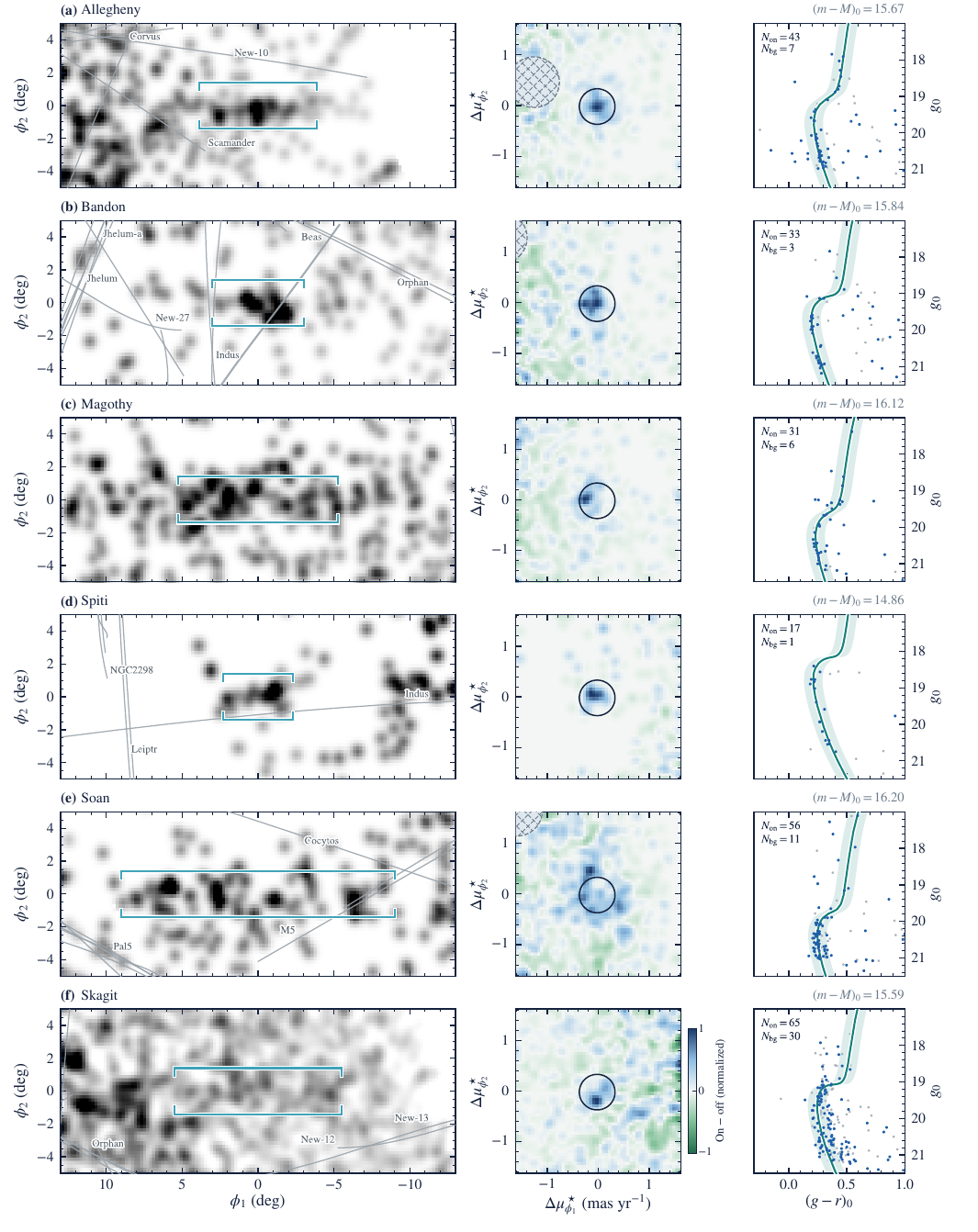}
\caption{Additional new candidates: (a) Allegheny, (b) Bandon, (c) Magothy, (d) Spiti, (e) Soan, (f) Skagit. Panels as in \figref{fig:rows_strong_1}.
\label{fig:rows_weaker_1}}
\end{figure*}

\begin{figure*}[tp]
\centering
\includegraphics[width=0.93\textwidth]{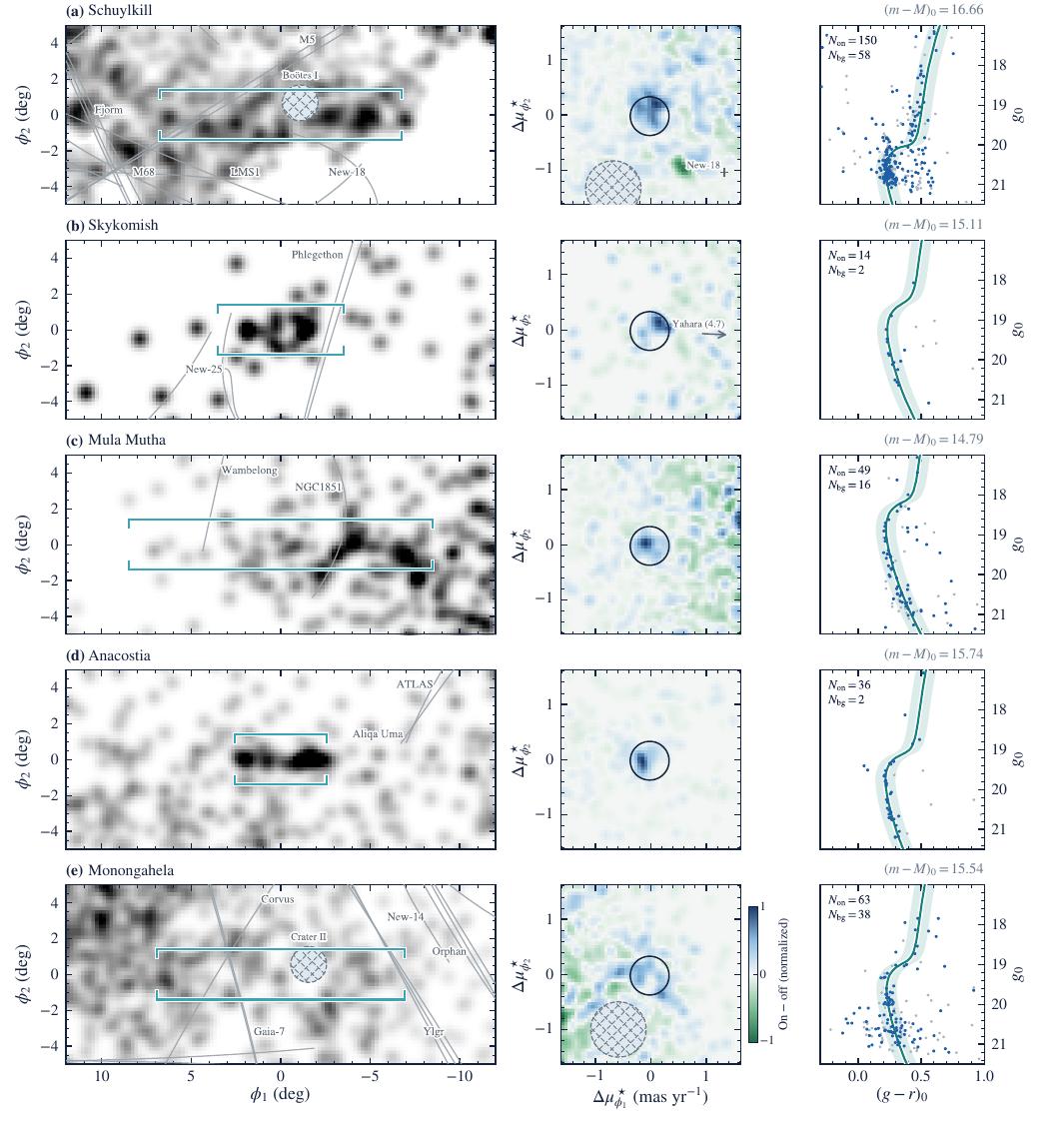}
\caption{Additional new candidates (continued): (a) Schuylkill, (b) Skykomish, (c) Mula Mutha, (d) Anacostia, (e) Monongahela. Panels as in \figref{fig:rows_strong_1}.
\label{fig:rows_weaker_2}}
\end{figure*}

We find 18\ new stream candidates and 3\ candidate extensions of known streams across the DELVE footprint (\figref{fig:footprint}), and we also recover several known streams. The new candidates are faint structures that lie at 9--22 \kpc, with the exception of Retaruke at 31.5 \kpc. Most of them are 5--20 deg long, and their widths range from that of a thin globular cluster stream to more than 1 \kpc. We divide them into 7\ strong candidates, which we consider the most promising targets for spectroscopic follow-up, and 11\ additional candidates, on the basis of their measured properties and our visual review of the candidate figures (\secref{subsec:blind_review}). Following the convention of the DES streams \citep{Shipp:2018}, we name the new candidates after rivers around the world (\appref{app:names}), and refer to the extensions by the known streams with which we associate them. \tabref{tab:stream_properties} lists the positions, distances, sizes, proper motions, and metallicities of the candidates and extensions, \tabref{tab:stream_derived} lists their stellar masses, surface brightnesses, and velocity dispersions, and Figures~\ref{fig:rows_strong_1}--\ref{fig:rows_weaker_2} show each of them. Below we describe the strong candidates (\secref{sec:res_strong}), the extensions of known streams (\secref{sec:res_ext}), the known streams that we recover (\secref{sec:res_known}), and the additional candidates (\secref{sec:res_weak}), and we summarize the remaining detections in \secref{sec:res_fp}.

\subsection{Strong new candidates} \label{sec:res_strong}

Our 7\ strong candidates (Figures~\ref{fig:rows_strong_1} and \ref{fig:rows_strong_2}) span a wide range of widths, from one narrow candidate with the width of a globular cluster stream (Patuxent) and one of intermediate width (Yahara) to five that are wider than 1 deg (Yaqui, Potomac, Brazos, Mfolozi, and Retaruke). Their widths suggest massive progenitors, possibly dwarf galaxies, although progenitor masses estimated from widths are only approximate (\secref{subsec:prop_disp}). Radial velocities and spectroscopic metallicities of their members are needed to confirm all of these candidates and to test the associations that we discuss below.

\begin{itemize}
\item \textbf{Patuxent} ($d = 9.6$ \kpc, $L = 12.7$ deg, $w = 38$ pc). It is the narrowest of our candidates and has a compact overdensity in proper motion and a stellar mass of about 600 \Msun\ in its detected segment.

\item \textbf{Yaqui} ($d = 14.3$ \kpc, $L = 16.4$ deg, $w = 296$ pc). Its stars, concentrated in proper motion, trace a main sequence, turnoff, and giant branch, and its proper motion and distance match those of the eastern end of the cataloged trailing tail of NGC 5466 \citep{Belokurov:2006b,Grillmair:2006c,Jensen:2021}. However, it lies $\approx$11 deg south of the tail, and the recent orbit of the cluster passes no closer than 8 deg. Its width and isochrone metallicity are similar to those of the tail and the cluster \citep{Jensen:2021}, so if the two are related, Yaqui is debris that has been pushed off the tail, for example by a perturbation \citep{El-Falou:2022,Yang:2022a}.

\item \textbf{Potomac} ($d = 19.7$ \kpc, $L = 33.9$ deg, $w = 494$ pc). It is the longest of our candidates and has a clear sequence along the isochrone in its color--magnitude diagram. At its western end it touches the track of Cocytos (\figref{fig:footprint}b) before diverging from it, but it is closer than Cocytos (19.7 compared with 24--27 \kpc) and differs from it in proper motion and radial velocity \citep{Aganze:2025}. It also differs from the stream of \citet{Tian:2024} in distance and radial velocity, so we treat it as a separate stream. A small, cold group of DESI stars along its track has a metallicity similar to that of Cocytos, so the two may have been accreted together, possibly with \Gaia-Enceladus \citep{Aganze:2025}.

\item \textbf{Brazos} ($d = 15.8$ \kpc, $L = 15.0$ deg, $w = 352$ pc). It is the only candidate whose proper motions resolve a velocity dispersion, $9.9^{+1.2}_{-1.4}$ \kms, somewhat larger than the 6.5 \kms\ expected from its width (\secref{subsec:prop_disp}). It lies next to a gap in the survey coverage, so only its western half is visible in the matched-filter map, but its eastern half also contains an excess of likely members ($24 \pm 5$ stars).

\item \textbf{Mfolozi} ($d = 15.8$ \kpc, $L = 22.0$ deg, $w = 279$ pc). It crosses Indus near its western end, at the same distance as Indus and at an angle of about 17 deg (\figref{fig:footprint}c), and its northern end lies 6--7 deg from Indus. Its proper motion differs from that of Indus by about 1.5 \masyr, mostly in $\mu_\delta$, which changes little along Indus, and this offset remains when we compare with the longer Indus track of \citet{Yang:2026}. We therefore consider Mfolozi a separate stream that crosses Indus.

\item \textbf{Yahara} ($d = 11.7$ \kpc, $L = 7.1$ deg, $w = 75$ pc). It is the shortest of our strong candidates. The globular clusters M30 and Pal 12 lie 4--6 deg from its track but are offset from it by more than 2 \masyr\ in proper motion and 0.7--1.0 mag in distance modulus \citep{Vasiliev:2021b}.

\item \textbf{Retaruke} ($d = 31.5$ \kpc, $L = 18.0$ deg, $w = 1013$ pc). It is the most distant and the widest of our candidates. It shares the proper motion of Turranburra \citep[within 0.2 \masyr;][]{Shipp:2019}, and its larger distance is consistent with the distance gradient along Turranburra \citep{Shipp:2018,Li:2022,Dominguez:2026}. However, it runs 8.5--11.6 deg north of the extrapolated track of Turranburra, diverging slowly, and it extends $\approx$9.5 deg beyond the end of Turranburra, so we list it as a new stream. Its isochrone is more metal-rich than that of Turranburra \citep{Li:2022,Webber:2026}, and at this proper motion it may be contaminated by disk stars \citep{Li:2022}.
\end{itemize}

\subsection{Extensions of known streams} \label{sec:res_ext}

Three of our candidates (\figref{fig:rows_extensions_1}b--d) appear to belong to known streams, but they lie beyond their cataloged tracks, are offset from them, or differ from them in distance, so if confirmed they would extend the known streams. None of them counts among the 39\ recovered known streams (\secref{sec:validation}).

\begin{itemize}
\item \textbf{Phoenix ext.\@} ($d = 12.7$ \kpc, $L = 9.3$ deg, $w = 108$ pc). The candidate lies along the extrapolated track of Phoenix \citep{Balbinot:2016,Shipp:2018} (\figref{fig:footprint}a), about 24 deg beyond the northern end of the track of \citet{Ibata:2024}, and its proper motion agrees to within 0.1--0.3 \masyr\ with that of an orbit through Phoenix at its position. It is closer than the cataloged stream, as expected because the orbit of Phoenix approaches us toward the north (simple orbits fitted to Phoenix reach 11--13.7 \kpc\ at the position of the candidate). However, it is wider than Phoenix \citep{Shipp:2018,Tavangar:2022,Patrick:2022}. Its isochrone metallicity is the lowest in \tabref{tab:stream_properties}, as expected if it belongs to Phoenix, one of the most metal-poor globular cluster streams known \citep{Wan:2020}.

\item \textbf{Ravi ext.\@} ($d = 21.1$ \kpc, $L = 16.0$ deg, $w = 346$ pc). The candidate is collinear with Ravi \citep{Shipp:2018} (\figref{fig:footprint}c), at a similar distance and width. If the two are associated, its \Gaia\ DR4 proper motion, $(\mu_{\alpha}, \mu_{\delta}) = (1.20, -3.77)$ \masyr, gives a confident proper motion for Ravi, from a different signal than the tentative estimate of \citet{Shipp:2019}, $(0.2, -1.6)$ \masyr, so associations that rest on that estimate, such as that of Ravi with Sylgr and NGC 5024 \citep{Bonaca:2021}, may need to be revisited. The candidate also lies in the region of Orphan-Chenab, but Orphan-Chenab is at 45--52 \kpc\ there and has a different proper motion \citep{Koposov:2019}, so we associate the candidate with Ravi.

\item \textbf{SGP-S ext.\@} ($d = 11.3$ \kpc, $L = 14.0$ deg, $w = 234$ pc). The candidate continues the northern end of SGP-S \citep{Yang:2022b,Ibata:2024} by $\sim$7 deg at a slightly larger distance (11.3 compared with 9.5 \kpc), and the orbit that \citet{Yang:2022b} fitted to SGP-S predicts a proper motion within 0.2--0.5 \masyr\ of that of the candidate and a distance of 11--13 \kpc\ at its position. However, the signal between the published end of the stream and the candidate is weak, so we consider the association tentative.
\end{itemize}

\subsection{Recovered known streams} \label{sec:res_known}

We also recover several known streams with new information on their distances, extents, or proper motions. Because these detections recover known streams within their published extents, we do not list them in \tabref{tab:stream_properties}.

\begin{itemize}
\item \textbf{Tian+24 stream} (\figref{fig:rows_extensions_1}a). We detect 33 deg of the retrograde stream at 30 \kpc\ that \citet{Tian:2024} identified in \Gaia\ DR3 proper motions, all within its published extent. Our detection shows a giant branch and a turnoff on a single isochrone, with a proper motion and distance that agree with those of their RR Lyrae. The turnoff lies below the magnitude limit of the \Gaia\ selections used to find the stream. A cold, metal-poor group of 12 DESI stars along the track has a mean velocity of $\approx -80$ \kms, close to the $-92$ \kms\ of the LAMOST stars of \citet{Tian:2024}, and the orbit that we compute with it is retrograde. The stream lies near Cocytos in Galactocentric distance and proper motion, but \citet{Aganze:2025} show that the two differ in radial velocity and angular momentum and probably have different origins.

\item \textbf{C-19.} We detect 16.6 deg of C-19 \citep{Martin:2022} at 16.3 \kpc. This detection lies along the southern extension of C-19 traced spectroscopically by \citet{Yuan:2025}.

\item \textbf{Cocytos.} We recover Cocytos \citep{Grillmair:2009} at its revised distance of $\approx$24 \kpc\ \citep{Aganze:2025,Tian:2025} rather than the 11 \kpc\ of the original detection (\figref{fig:footprint}b). Our detection, which adds fainter main-sequence and turnoff stars, follows 31 deg of the track with a distance and proper motion that agree with those of \citet{Aganze:2025}, and its width and metallicity are closer to their values than to those of the original narrow stream. Thirteen of their 14 members near our track pass our proper motion selection, and a cold group of DESI stars along the track follows their radial velocity trend.

\item \textbf{Wambelong.} We measure a confident \Gaia\ DR4 proper motion for Wambelong, $(\mu_{\alpha}, \mu_{\delta}) = (0.11 \pm 0.05, 0.89 \pm 0.05)$ \masyr\ at $(\alpha, \delta) = (85.14, -40.79)$ deg, by comparing the proper motions of isochrone-selected stars along its cataloged track with those in offset control regions, as we do for all known streams without a proper motion in \texttt{galstreams}. This is a different signal from the tentative estimate of \citet{Shipp:2019}, $(2.0, -0.1)$ \masyr, which \citet{Bonaca:2021} used to place Wambelong in a retrograde group of streams, so that grouping should be revisited.

\item \textbf{Mandovi and Platte.} We also independently detect Mandovi and Platte, two of the streams discovered in Euclid DR1 imaging by \citet{Pelissier:inprep}.
\end{itemize}

\subsection{Additional new candidates} \label{sec:res_weak}

The additional candidates (Figures~\ref{fig:rows_weaker_1} and \ref{fig:rows_weaker_2}) generally contain fewer stars or have wider and patchier signals than the strong candidates, so we consider them less secure.

\begin{itemize}
\item \textbf{Allegheny} ($d = 13.6$ \kpc, $w = 101$ pc). Its proper motion is small (1.3 \masyr), so part of its excess may come from distant field stars and unresolved background sources.
\item \textbf{Bandon} ($d = 14.7$ \kpc, $w = 140$ pc). It is a compact overdensity rather than an elongated stream, with most of its excess within $\sim$3 deg, and it lies near the end of Beas but differs from Beas in proper motion by $\approx$2 \masyr.
\item \textbf{Magothy} ($d = 16.7$ \kpc, $w = 316$ pc). Its proper motion is close to that of the Phoenix extension, but it does not lie along its track, and it has too few excess stars to characterize further.
\item \textbf{Spiti} ($d = 9.4$ \kpc, $w = 80$ pc). It contains few stars, but its velocity dispersion ($<3.7$ \kms) is consistent with a cold stream.
\item \textbf{Soan} ($d = 17.4$ \kpc, $w = 459$ pc). It is wide, and we trim its track to the part that contains its excess. It overlaps Potomac on the sky, in the region of the Virgo overdensity, at a similar distance (17.4 compared with 19.7 \kpc) and with a proper motion within $\approx$1 \masyr\ of that of Potomac, so the two may trace related debris (\secref{subsec:disc_routes}).
\item \textbf{Skagit} ($d = 13.1$ \kpc, $w = 160$ pc). Most of its excess, including the only excess at the turnoff, lies in a small patch at its southern end, with a fainter excess extending 6--8 deg to the north, so it may be a disrupted progenitor with a tail or a denser part of a stream.
\item \textbf{Schuylkill} ($d = 21.5$ \kpc, $w = 588$ pc). It has nearly the proper motion of LMS-1 at a slightly larger distance, but it crosses the track of LMS-1 at an angle of 23 deg.
\item \textbf{Skykomish} ($d = 10.5$ \kpc, $w = 163$ pc). It contains few stars, but it has one blue horizontal branch star at its distance and an upper limit on its velocity dispersion consistent with a cold stream. It crosses Yahara on the sky with a proper motion that differs by $\approx$5 \masyr.
\item \textbf{Mula Mutha} ($d = 9.1$ \kpc, $w = 154$ pc). It has a low density of stars along its 17 deg track, but its proper motion differs by 3--5 \masyr\ from those of the nearby NGC 1851 and Wambelong.
\item \textbf{Anacostia} ($d = 14.1$ \kpc, $w = 45$ pc). It is the narrowest of our candidates after Patuxent and, like Patuxent, has the width of a globular cluster stream (\secref{subsec:disc_routes}). It has a compact overdensity in proper motion, about 40 members, a stellar mass of a few hundred \Msun, and a velocity dispersion below 5.3 \kms.
\item \textbf{Monongahela} ($d = 12.8$ \kpc, $w = 404$ pc). It is the widest of the additional candidates on the sky (1.8 deg), and its on-stream region is also overdense at other proper motions, so we trim it to the half of the fitted track that contains its excess. The dwarf galaxy Crater II lies within its on-stream region and is masked. Although the orbit of Crater II runs along Monongahela in projection, Crater II is about nine times farther away and differs from it in proper motion by $\approx$1.2 \masyr, so the two are unrelated.
\end{itemize}

\subsection{Other detections} \label{sec:res_fp}

Of the 244\ candidates of the search that pass our cuts, 56\ match a candidate that we reviewed individually (\secref{subsec:blind_review}). Of the other 188, 59\ lie along the tracks of 34 cataloged streams, up to 11 along Indus (\secref{sec:validation}), 19\ lie on the Sagittarius stream, 15\ coincide with globular clusters and 8\ with dwarf galaxies in the footprint, and 1\ lies on the outskirts of the Magellanic Clouds. The remaining 86\ have no known counterpart, and 18\ of these are shorter than 6 deg, so we expect many of them to be false detections.
\section{Discussion} \label{sec:discussion}

\subsection{A population of faint, nearby streams} \label{subsec:disc_routes}

\begin{figure*}
\centering
\includegraphics[width=\textwidth]{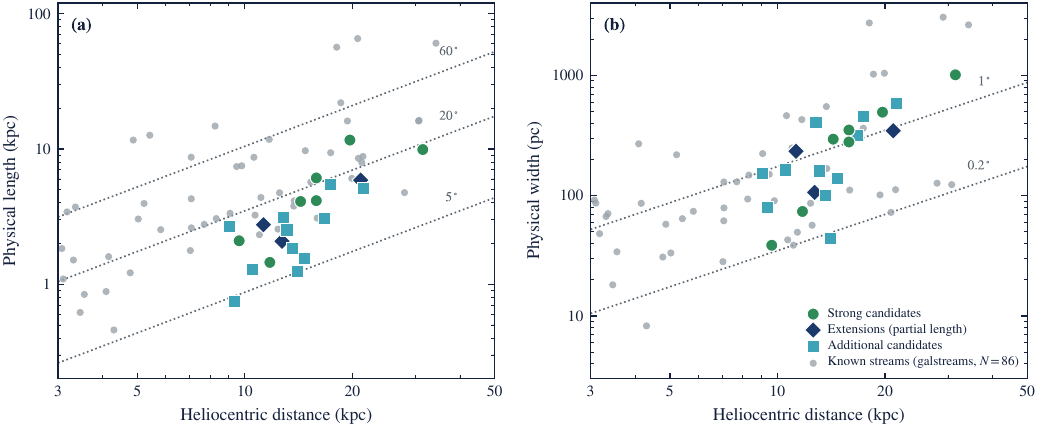}
\caption{Physical size against heliocentric distance for the stream candidates and the cataloged streams in \texttt{galstreams}. (a) Physical length. (b) Physical width. Strong candidates are green circles, additional candidates teal squares, and extensions of known streams dark blue diamonds (whose lengths are partial).
 Gray points are the 86 \texttt{galstreams} streams with distances in (a) and the 82 with a cataloged width in (b). Dotted lines show constant angular size (length 5, 20, and 60 deg; width 0.2 and 1 deg).}
\label{fig:dist_size}
\end{figure*}

All but one of our 18\ new candidates lie at distances of 9--22 \kpc\ ($14.8 \leq (m-M) \leq 16.7$), and only Retaruke lies farther, at 31.5 \kpc. We attribute this distribution to the design of the search, which requires a group of excess stars with precise proper motions in a single tile and therefore favors nearby streams whose main sequences are bright enough for \Gaia\ to measure precise proper motions for many members. \figref{fig:dist_size} compares the physical lengths and widths of the candidates with those of the cataloged streams in \texttt{galstreams}. Most of the candidates are 5--20 deg long, at the short end of the range of cataloged streams at similar distances. Because the search requires an excess within single tiles, some of them may be the densest segments of longer streams. Their widths range from those of thin globular cluster streams to more than 1 \kpc.

\begin{figure}[ht!]
\centering
\includegraphics[width=0.95\columnwidth]{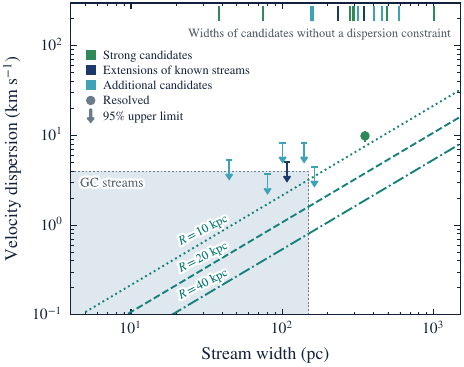}
\caption{Physical width and velocity dispersion of the candidates (colored by group; arrows are 95\% upper limits) where the dispersion fit converges. Ticks along the top axis mark the physical widths of the candidates for which the fit gives no constraint, colored by group. Lines show the tidal scaling $\sigma_v = v_c\,w/R$ with $v_c = 215$ \kms\ for $R = 10$, 20, and 40 \kpc; the shaded region marks where the globular cluster streams of \citet{Li:2022} lie ($w \lesssim 150$ pc, $\sigma_v \lesssim 4$ \kms), whereas their dwarf galaxy streams are wider ($w \gtrsim 200$ pc) and mostly kinematically hotter. The boundary is approximate: the two populations overlap in $\sigma_v$, and \citet{Li:2022} classify progenitors mainly by metallicity dispersion.
\label{fig:width_disp}}
\end{figure}

\begin{figure}[ht!]
\centering
\includegraphics[width=0.95\columnwidth]{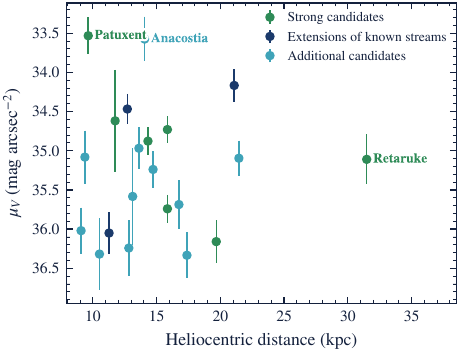}
\caption{Mean surface brightness of the candidates as a function of heliocentric distance, colored by group as in \figref{fig:footprint}; error bars combine the uncertainties in $M_V$, in the width, and 0.1 mag in the distance modulus.
\label{fig:sb}}
\end{figure}

The candidates are also faint, and 19 of the 21 have mean surface brightnesses fainter than 34 mag\,arcsec$^{-2}$ (\figref{fig:sb}), whereas the streams discovered with a matched filter in DES have surface brightnesses of 31.9--34.3 mag\,arcsec$^{-2}$ \citep{Shipp:2018}. Of the 10 candidates whose excess along the track we measured in matched-filter maps of the deep DELVE photometry (\secref{subsec:blind_review}), only three (Patuxent, Retaruke, and Mfolozi) exceed $3\sigma$ along their tracks. For nearby streams, the density of foreground stars at the magnitude of the turnoff is high enough that a matched filter in photometry alone has little contrast, whereas a selection in proper motion removes most of the foreground before any spatial filtering. Streams found kinematically therefore tend to be closer and of lower surface density than those found in photometric surveys \citep{Malhan:2018,Ibata:2024,Bonaca:2025}, and most of our candidates would be difficult to find with photometry alone. The stellar masses of their detected segments, $\sim 10^2$--$10^4$\,\Msun\ (\tabref{tab:stream_derived}), are comparable to the rough estimates for many streams in the STREAMFINDER atlas, about 40\% of which lie below $10^3$\,\Msun\ \citep{Ibata:2024}. Our candidates therefore belong to a population of faint, nearby streams that becomes accessible when deep photometry is combined with \Gaia\ DR4 proper motions.

The widths and velocity dispersions of the candidates point to the nature of their progenitors. Globular cluster streams are narrow and dynamically cold, while the debris of a dwarf galaxy is wider and hotter, with a velocity dispersion that matches its width, although a globular cluster stream can also be broadened well beyond the width set by its progenitor (\secref{subsec:prop_disp}), as for NGC 5466 \citep{Jensen:2021}. The two narrowest candidates, Patuxent and Anacostia (38--45\ pc), have the widths of thin globular cluster streams such as GD-1, Palomar 5, and Phoenix \citep[30--53 pc;][]{Shipp:2018,Patrick:2022}. Their stellar masses of a few hundred \Msun\ over segments only 1--2 \kpc\ long correspond to $\sim$270--300\,\Msun\,\kpc$^{-1}$, at or below the lowest values among known thin streams \citep[$\sim$300--500\,\Msun\,\kpc$^{-1}$;][]{Patrick:2022}. Their compact overdensities in proper motion, and the low velocity dispersion of Anacostia, are consistent with disrupted globular clusters. At the other extreme, 10 of the 21 candidates are wider than 1 deg (\secref{subsec:prop_width}), and for these the velocity dispersion distinguishes dwarf galaxy debris from a broadened globular cluster stream. Brazos, which is 1.3 deg (352 pc) wide, has the one resolved dispersion among our candidates, $9.9^{+1.2}_{-1.4}$ \kms, which is somewhat larger than the 6.5 \kms\ predicted from its width (\figref{fig:width_disp}) and consistent with dwarf galaxy debris. For the other wide candidates the proper motions do not yet constrain the dispersion, and measuring it will require radial velocities of their members.

Several of the candidates lie near known streams and resemble them in proper motion or distance without lying along their tracks, namely Yaqui near the trailing tail of NGC 5466, Retaruke near Turranburra, Mfolozi, which crosses Indus, and Potomac, which touches the track of Cocytos (\secref{sec:res_strong}). Radial velocities will show whether these are debris of the nearby known streams or unrelated streams. Three of our candidates, Potomac, Brazos, and Soan, lie at 16--20 \kpc\ with similar proper motions in a crowded region of the halo that also contains Cocytos, the stream of \citet{Tian:2024}, the leading arm of the Sagittarius stream \citep{Aganze:2025}, and the Virgo overdensity, which covers more than 1000 deg$^2$ at distances of 6--20 \kpc\ \citep{Juric:2008} and is usually interpreted as debris of a radial merger \citep{Donlon:2019}. Some of the stars of these candidates may therefore belong to the Virgo overdensity rather than to streams.

\subsection{Recovery of known streams and limitations} \label{subsec:blind_caveats}

\label{sec:validation}\label{subsec:val_blind}Of the 109\ \texttt{galstreams} streams with at least 5 deg of track in the footprint, 35\ have cataloged distances and proper motions within the ranges of the search. We recover 25\ of these as candidates that pass our cuts and detect another 4\ below the cuts. Including the streams without a cataloged distance or proper motion, we recover 39\ known streams, among them Tucana III, Indus, Jhelum, Phoenix, ATLAS-Aliqa Uma, and Beas \citep{Shipp:2026}, whereas of the 35\ streams whose cataloged proper motions or distances lie outside the ranges of the search we recover only 1. Because we tuned some of the detection thresholds and cuts of the search using the recovery of known streams, this recovery is not an independent estimate of the completeness of the search.

The search is designed for thin, old, metal-poor streams with proper motions within $\pm8$ \masyr\ in each component and distance moduli $14.5 \leq (m-M) \leq 18.5$, so structures broader than its on-stream regions are absorbed into the background and younger or more metal-rich debris is harder to detect. Spectroscopic follow-up will confirm which of our candidates are streams and measure their velocities and metallicities. We leave a measurement of the completeness of the search and a full calibration of its false detections to future work.
\section{Summary and Conclusions} \label{sec:conclusions}

We searched $\approx$16{,}000\ deg$^2$ of DELVE DR3 photometry combined with \Gaia\ DR4 proper motions for stellar streams with \texttt{Wayfinding}, which follows overdensities in proper motion among stars on an old, metal-poor isochrone across the sky. The \Gaia\ DR4 proper motions are precise enough to select main-sequence stars in halo streams out to $\sim$20 \kpc\ and giants well beyond, which allows a kinematic search for faint streams over a large fraction of the sky. Our main conclusions are as follows.

\begin{itemize}
\item \textbf{New stream candidates.} We find 18\ new stream candidates, which we divide into 7\ strong candidates and 11\ additional candidates (\secref{sec:res_strong} and \secref{sec:res_weak}). The two narrowest, Patuxent among the strong candidates and Anacostia among the additional candidates, are 38--45\ pc wide, comparable to the widths of globular cluster streams \citep{Patrick:2022}.
\item \textbf{Extensions of known streams.} We find 3\ candidate extensions of known streams, of Phoenix, Ravi, and SGP-S (\secref{sec:res_ext}).
\item \textbf{Known streams.} Of the 35\ known streams with at least 5 deg of track in the footprint whose cataloged distances and proper motions lie within the ranges of the search, \texttt{Wayfinding} recovers 25\ and detects another 4\ below its cuts (\secref{sec:validation}). It also recovers Cocytos at $\approx$24 \kpc, the revised distance of \citet{Aganze:2025}, and 33 deg of the retrograde stream of \citet{Tian:2024} down to its main-sequence turnoff, as well as 16.6 deg of the southern extension of C-19 \citep{Yuan:2025}, and it independently detects Mandovi and Platte, two of the streams discovered in Euclid DR1 imaging by \citet{Pelissier:inprep} (\secref{sec:res_known}). We measure confident \Gaia\ DR4 proper motions for Wambelong and, if our candidate extension is part of Ravi, for Ravi. Both come from different signals than the tentative estimates of \citet{Shipp:2019}.
\item \textbf{A population of faint streams.} All but one of the new candidates lie at 9--22 \kpc, with stellar masses of $\sim 10^2$--$10^4$\,\Msun\ in their detected segments and mean surface brightnesses of 33--37\ mag\,arcsec$^{-2}$ (\tabref{tab:stream_derived}). Most would therefore be difficult to find with photometry alone (\secref{subsec:disc_routes}). The \Gaia\ proper motions constrain the velocity dispersion for seven of the candidates, and radial velocities are needed for the rest (\secref{subsec:prop_disp}).
\end{itemize}

The strong candidates are the first targets for spectroscopic follow-up. Radial velocities and metallicities from multi-object spectroscopic surveys such as $S^5$ \citep{Li:2019}, 4MOST \citep{deJong:2019}, Via \citep{Via:2026}, and, for the candidates in the north of the footprint, DESI \citep{Cooper:2023}, would establish which candidates are coherent streams and, through their velocity dispersions, help distinguish globular cluster from dwarf galaxy progenitors. Rubin LSST, Euclid, and Roman will also image large areas of the sky several magnitudes deeper than DELVE, and LSST and Roman will measure proper motions for stars well below the \Gaia\ limit. Applied to these data, \texttt{Wayfinding} can extend the search to fainter and more distant streams throughout the halo, toward a more complete census of the streams that trace the assembly of the Milky Way and the distribution of its dark matter.

\section*{Data Availability}
The tables of candidate properties and the catalog of candidate member stars are available on Zenodo at \dataset[doi:10.5281/zenodo.24979642]{https://doi.org/10.5281/zenodo.24979642}.

\begin{acknowledgments}
The authors acknowledge support from the DiRAC Institute in the Department of Astronomy at the University of Washington. The DiRAC Institute is supported through generous gifts from the Charles and Lisa Simonyi Fund for Arts and Sciences, Janet and Lloyd Frink, and the Washington Research Foundation. This material is based upon work supported by the National Science Foundation under Grant No.~2607217.

The DELVE project is partially supported by the NASA Fermi Guest Investigator Program Cycle 9 No.~91201 and by Fermilab LDRD project L2019-011. This material is based upon work supported by the National Science Foundation under Grant No.~AST-2108168, AST-2108169, AST-2307126, and AST-2407526. This research award is partially funded by a generous gift of Charles Simonyi to the NSF Division of Astronomical Sciences. The award is made in recognition of significant contributions to Rubin Observatory's Legacy Survey of Space and Time. Any opinions, findings, and conclusions or recommendations expressed in this material are those of the author(s) and do not necessarily reflect the views of the National Science Foundation.

This project used data obtained with the Dark Energy Camera (DECam), which was constructed by the Dark Energy Survey (DES) collaboration. Funding for the DES Projects has been provided by the U.S. Department of Energy, the U.S. National Science Foundation, the Ministry of Science and Education of Spain, the Science and Technology Facilities Council of the United Kingdom, the Higher Education Funding Council for England, the National Center for Supercomputing Applications at the University of Illinois at Urbana-Champaign, the Kavli Institute of Cosmological Physics at the University of Chicago, the Center for Cosmology and Astro-Particle Physics at the Ohio State University, the Mitchell Institute for Fundamental Physics and Astronomy at Texas A\&M University, Financiadora de Estudos e Projetos, Funda{\c c}{\~a}o Carlos Chagas Filho de Amparo {\`a} Pesquisa do Estado do Rio de Janeiro, Conselho Nacional de Desenvolvimento Cient{\'i}fico e Tecnol{\'o}gico and the Minist{\'e}rio da Ci{\^e}ncia, Tecnologia e Inova{\c c}{\~a}o, the Deutsche Forschungsgemeinschaft and the Collaborating Institutions in the Dark Energy Survey.

The Collaborating Institutions are Argonne National Laboratory, the University of California at Santa Cruz, the University of Cambridge, Centro de Investigaciones Energ{\'e}ticas, Medioambientales y Tecnol{\'o}gicas-Madrid, the University of Chicago, University College London, the DES-Brazil Consortium, the University of Edinburgh, the Eidgen{\"o}ssische Technische Hochschule (ETH) Z{\"u}rich, Fermi National Accelerator Laboratory, the University of Illinois at Urbana-Champaign, the Institut de Ci{\`e}ncies de l'Espai (IEEC/CSIC), the Institut de F{\'i}sica d'Altes Energies, Lawrence Berkeley National Laboratory, the Ludwig-Maximilians Universit{\"a}t M{\"u}nchen and the associated Excellence Cluster Universe, the University of Michigan, NSF NOIRLab, the University of Nottingham, The Ohio State University, the University of Pennsylvania, the University of Portsmouth, SLAC National Accelerator Laboratory, Stanford University, the University of Sussex, Texas A\&M University, and the OzDES Membership Consortium.

Based in part on observations at NSF Cerro Tololo Inter-American Observatory at NSF NOIRLab (NOIRLab Prop.~ID 2012B-0001, PI: J.~Frieman; NOIRLab Prop.~ID 2019A-0305, PI: A.~Drlica-Wagner), which is managed by the Association of Universities for Research in Astronomy (AURA) under a cooperative agreement with the National Science Foundation.

The DES data management system is supported by the National Science Foundation under Grant Numbers AST-1138766 and AST-1536171. The DES participants from Spanish institutions are partially supported by MICINN under grants PID2021-123012, PID2021-128989, PID2022-141079, SEV-2016-0588, CEX2020-001058-M and CEX2020-001007-S, some of which include ERDF funds from the European Union. IFAE is partially funded by the CERCA program of the Generalitat de Catalunya. We acknowledge support from the Brazilian Instituto Nacional de Ci{\^e}ncia e Tecnologia (INCT) do e-Universo (CNPq grant 465376/2014-2).

This work has made use of data from the European Space Agency (ESA) mission \Gaia\ (\url{https://www.cosmos.esa.int/gaia}), processed by the \Gaia\ Data Processing and Analysis Consortium (DPAC, \url{https://www.cosmos.esa.int/web/gaia/dpac/consortium}). Funding for the DPAC has been provided by national institutions, in particular the institutions participating in the \Gaia\ Multilateral Agreement.

This research used data obtained with the Dark Energy Spectroscopic Instrument (DESI). DESI construction and operations is managed by the Lawrence Berkeley National Laboratory. This material is based upon work supported by the U.S. Department of Energy, Office of Science, Office of High-Energy Physics, under Contract No.~DE--AC02--05CH11231, and by the National Energy Research Scientific Computing Center, a DOE Office of Science User Facility under the same contract. Additional support for DESI was provided by the U.S. National Science Foundation (NSF), Division of Astronomical Sciences under Contract No.~AST-0950945 to the NSF's National Optical-Infrared Astronomy Research Laboratory; the Science and Technology Facilities Council of the United Kingdom; the Gordon and Betty Moore Foundation; the Heising-Simons Foundation; the French Alternative Energies and Atomic Energy Commission (CEA); the National Council of Humanities, Science and Technology of Mexico (CONAHCYT); the Ministry of Science and Innovation of Spain (MICINN), and by the DESI Member Institutions: \url{www.desi.lbl.gov/collaborating-institutions}. The DESI collaboration is honored to be permitted to conduct scientific research on I'oligam Du'ag (Kitt Peak), a mountain with particular significance to the Tohono O'odham Nation. Any opinions, findings, and conclusions or recommendations expressed in this material are those of the author(s) and do not necessarily reflect the views of the U.S. National Science Foundation, the U.S. Department of Energy, or any of the listed funding agencies.

Funding for the Sloan Digital Sky Survey V has been provided by the Alfred P. Sloan Foundation, the Heising-Simons Foundation, the National Science Foundation, and the Participating Institutions. SDSS acknowledges support and resources from the Center for High-Performance Computing at the University of Utah. SDSS telescopes are located at Apache Point Observatory, funded by the Astrophysical Research Consortium and operated by New Mexico State University, and at Las Campanas Observatory, operated by the Carnegie Institution for Science. The SDSS web site is \url{www.sdss.org}. SDSS is managed by the Astrophysical Research Consortium for the Participating Institutions of the SDSS Collaboration, including the Carnegie Institution for Science, Chilean National Time Allocation Committee (CNTAC) ratified researchers, Caltech, the Gotham Participation Group, Harvard University, Heidelberg University, The Flatiron Institute, The Johns Hopkins University, L'Ecole polytechnique f\'{e}d\'{e}rale de Lausanne (EPFL), Leibniz-Institut f\"{u}r Astrophysik Potsdam (AIP), Max-Planck-Institut f\"{u}r Astronomie (MPIA Heidelberg), Max-Planck-Institut f\"{u}r Extraterrestrische Physik (MPE), Nanjing University, National Astronomical Observatories of China (NAOC), New Mexico State University, The Ohio State University, Pennsylvania State University, Smithsonian Astrophysical Observatory, Space Telescope Science Institute (STScI), the Stellar Astrophysics Participation Group, Universidad Nacional Aut\'{o}noma de M\'{e}xico, University of Arizona, University of Colorado Boulder, University of Illinois at Urbana-Champaign, University of Toronto, University of Utah, University of Virginia, Yale University, and Yunnan University.

Portions of the text of this manuscript were drafted and edited with the assistance of the Claude large language model (Anthropic), which was also used to help write and debug analysis and plotting code. The authors reviewed all text, validated all code outputs, and take full responsibility for the content and conclusions of this work.
\end{acknowledgments}

\facilities{Blanco (DECam), Gaia}

\software{Astropy \citep{Astropy:2013,Astropy:2018,Astropy:2022}, gala \citep{Price-Whelan:2017}, HEALPix/healpy \citep{Gorski:2005,Zonca:2019}, HATS and LSDB \citep{Caplar:2025}, Matplotlib \citep{Hunter:2007}, NumPy \citep{Harris:2020}, ugali \citep{Bechtol:2015}, JAX \citep{Bradbury:2018}, skyproj (\url{https://github.com/LSSTDESC/skyproj})}

\clearpage
\appendix
\section{Stream Names} \label{app:names}

Our new candidates are named after rivers around the world, continuing the convention of the streams discovered in DES \citep{Shipp:2018}. \tabref{tab:names} gives the location of each river and an approximate pronunciation of its name.

\begin{deluxetable}{lll}[h!]
\tabletypesize{\scriptsize}
\tablewidth{0pt}
\tablecaption{Names of the new stream candidates \label{tab:names}}
\tablehead{\colhead{Name} & \colhead{River location} & \colhead{Pronunciation}}
\startdata
\cutinhead{Strong candidates}
Patuxent & Maryland, USA & puh-TUK-sent \\
Yaqui & Sonora, Mexico & YAH-kee \\
Potomac & Maryland, Virginia, West Virginia, and Washington, DC, USA & puh-TOH-mik \\
Brazos & Texas, USA & BRAH-zohs \\
Mfolozi & KwaZulu-Natal, South Africa & oom-foh-LOH-zee \\
Yahara & Wisconsin, USA & yuh-HAIR-uh \\
Retaruke & Manawat\={u}-Whanganui, New Zealand & reh-tah-ROO-keh \\
\cutinhead{Additional candidates}
Allegheny & Pennsylvania and New York, USA & al-uh-GAY-nee \\
Bandon & County Cork, Ireland & BAN-dun \\
Magothy & Maryland, USA & MA-guth-ee \\
Spiti & Himachal Pradesh, India & SPIH-tee \\
Soan & Punjab, Pakistan & SOHN \\
Skagit & Washington, USA, and British Columbia, Canada & SKAJ-it \\
Schuylkill & Pennsylvania, USA & SKOO-kul \\
Skykomish & Washington, USA & sky-KOH-mish \\
Mula Mutha & Maharashtra, India & MOO-lah MOO-tah \\
Anacostia & Maryland and Washington, DC, USA & an-uh-KOSS-tee-uh \\
Monongahela & West Virginia and Pennsylvania, USA & muh-NON-guh-HEE-luh \\
\enddata
\tablecomments{Capitals mark the stressed syllable. The candidate extensions of known streams take the names of those streams and are not listed here.}
\end{deluxetable}

\bibliography{refs}{}
\bibliographystyle{aasjournalv7}

\end{document}